\documentclass[preprint,12pt,fleqn]{elsarticle}
\usepackage[T1]{fontenc}
\usepackage{amsmath,amssymb,amsthm,enumitem,lmodern,microtype,booktabs,needspace}
\usepackage[hidelinks]{hyperref}
\hypersetup{
  pdftitle={On Filler Automata},
  pdfauthor={Zhao Shen, Chenghe Xu},
  pdfsubject={State recovery with filler automata for a prescribed pair of automata},
  pdfkeywords={filler automata, prime automata, divisibility, synchronous products, state recovery, state complexity}
}
\biboptions{numbers,sort&compress}
\allowdisplaybreaks
\setlist[enumerate]{leftmargin=2.2em,itemsep=2pt,topsep=3pt}
\setlist[itemize]{leftmargin=2em,itemsep=2pt,topsep=3pt}
\newtheorem{theorem}{Theorem}[section]
\newtheorem{proposition}[theorem]{Proposition}
\newtheorem{corollary}[theorem]{Corollary}
\theoremstyle{definition}
\newtheorem{example}[theorem]{Example}
\newcommand{\A}{\mathcal A}
\newcommand{\B}{\mathcal B}
\newcommand{\C}{\mathcal C}
\newcommand{\FA}{F_{\A}}
\newcommand{\FB}{F_{\B}}
\newcommand{\FC}{F_{\C}}
\newcommand{\eps}{\varepsilon}
\newcommand{\lcmop}{\operatorname{lcm}}
\begin{document}
\begin{frontmatter}
\title{On Filler Automata}
\author{Zhao Shen}
\author{Chenghe Xu}
\begin{abstract}
An automaton is prime if, whenever its state can be recovered from the
states of two machines reading the same input, one of the machines already
determines its state. Now prescribe two automata $\A,\B$ whose states do
not determine one another. We call $\C$ a \emph{filler automaton for
$\A$ given $\B$} if the states of $\B$ and $\C$ together determine
the state of $\A$, while $\C$ alone leaves at least two states of
$\A$ indistinguishable. We characterize existence by determining when
a filler can identify two words distinguished by $\A$. For finite $\A,\B$, existence
implies a polynomial upper bound on the number of states needed. We
give sharp lower bounds when only the two state counts are prescribed
and exact minima for one-letter automata and for counters driven by
separate letters. For example, counters of coprime moduli \(n,m\ge2\)
require exactly \(nm+1\) states in a filler that works in both directions.
For a finite prescribed pair we also characterize when the two
directions admit fillers for which one reading determines the other.
For two counters with noncoprime moduli, we
also determine exactly what state information their individually
smallest fillers share.
\end{abstract}
\end{frontmatter}

\section{Introduction}
A question about prime automata is the starting point of this paper.
Suppose three deterministic machines read the same input, one letter
at a time. Write $\A\mid\mathcal D$ if the current state of $\mathcal D$
always determines the current state of $\A$. The product
$\B\times\C$ records the pair of current states. In Yao's sense, $\A$
is \emph{prime} if, for every pair of machines over its alphabet,
\[
  \A\mid\B\times\C
  \quad\Longrightarrow\quad
  \A\mid\B\ \text{or}\ \A\mid\C .
\]
Here the quantifier ranges over the class of automata under consideration.
To disprove primality one may choose both factors
$\B$ and $\C$~\cite{yao,shen,zhaoxu}. What if $\B$ has already been
chosen? Knowing that $\A$ is not prime does not tell us whether this
particular $\B$ can contribute to the recovery of $\A$.

Take two prescribed automata $\A,\B$ such that $\A\nmid\B$ and
$\B\nmid\A$. We call such a pair \emph{incomparable}. With $\A$ as
the target, we seek a machine $\C_1$ that supplies the state information
missing from $\B$. Exchanging the roles of $\A$ and $\B$ gives the
corresponding question for $\C_2$. The requirements are
\begin{equation}\label{eq:two-directions}
 \begin{aligned}
  \A\mid\B\times\C_1, &\qquad \A\nmid\C_1,\\
  \B\mid\A\times\C_2, &\qquad \B\nmid\C_2 .
 \end{aligned}
\end{equation}
We call any $\C_1$ satisfying the first line a \emph{filler automaton
for $\A$ given $\B$}, or simply a \emph{filler}. When $\B$ gives the
same reading on two inputs that $\A$ distinguishes, the filler must
distinguish those inputs. It must also give the same reading on some
pair that $\A$ distinguishes, so recovery still uses $\B$. The second
line defines a filler for $\B$ given $\A$. A \emph{common filler} for
$\A,\B$ is one automaton that satisfies both lines.

For example, let $\A$ and $\B$ count the length of the input modulo
$12$ and $18$, respectively. From $\B$ one can read the length modulo
$3$. A counter modulo $4$ is a filler for $\A$ given $\B$.
Indeed, the residues modulo $3$ and $4$ determine the residue modulo
$12$, while lengths $0$ and $4$ give the same filler state and
different $\A$-states. In the reverse direction, $\A$ gives the parity
of the length. A counter modulo $9$ fills in the rest, since parity
and the residue modulo $9$ determine the residue modulo $18$. The
modulo-$9$ counter alone cannot distinguish lengths $0$ and $9$.
This example raises three
questions. Which prescribed pairs admit a filler? When one exists,
how much must it remember? Once a filler has been chosen in each direction,
must the two choices
be different, or can one reading even be recovered from the other?

We answer the existence question first. A filler must reach the same
state on two words that the target distinguishes. It will then give the
same reading after any common continuation of those words. Section~\ref{sec:exist}
turns this observation into a test on two words. We then bound the number
of states and compute the minima for one-letter machines and for two
counters advanced by different letters
(Sections~\ref{sec:fixed-bounds} and~\ref{sec:families}).
Section~\ref{sec:relations} compares the two directions, first
without a size bound and then for fillers attaining the separate minima.

Prescribing one component has precedents in sequential-machine
decomposition. Curtis asked how to choose a decomposition when one
machine has already been realized~\cite[p.~45]{curtis}. Ga\v zi and
Rovan study pairs of machines whose joint state determines the state
of a target, imposing bounds on both component sizes in their
definition of nontriviality~\cite[Definition~2.2]{gazirovan}.
Recovery in both directions also occurs in fault-tolerant state
machines, where a backup permits recovery of either of two machines from
the survivor and the backup~\cite{fusion}. If the backup state itself
is determined by the product state, it meets both nondivisibility
conditions in~\eqref{eq:two-directions} exactly when it leaves two
product states indistinguishable. Indeed, if the backup determines
either original state, the recovery rule gives the other as well.
Balasubramanian and Garg also test backups whose states can depend on
the history leading to a product state~\cite[Section~8]{fusionoutside}.
We allow this dependence when minimizing the size of a filler.

\section{When does a filler exist?}\label{sec:exist}
\subsection{Words, states and divisibility}
Fix a nonempty input alphabet $\Sigma$. Write $\Sigma^*$ for the set
of finite words over $\Sigma$, $\eps$ for the empty word, and
$\Sigma^+$ for the nonempty words. Juxtaposition denotes concatenation,
$|w|$ the length of $w$, and $w^k$ the concatenation of $k$ copies
of $w$, with $w^0=\eps$. An automaton $\mathcal X$ has a state set
$S_{\mathcal X}$, an initial state $i_{\mathcal X}$, and a transition
defined on every state and letter. We write $s\cdot d$ for the next
state on letter $d$ and extend this to words by
$s\cdot\eps=s$ and $s\cdot(wd)=(s\cdot w)\cdot d$. In particular,
$F_{\mathcal X}(w)=i_{\mathcal X}\cdot w$ is the state after input $w$.
Every state is assumed reachable from the initial state. Write
$|\mathcal X|=|S_{\mathcal X}|$. The state set and alphabet may be
infinite unless a finiteness assumption is stated.

The \emph{reachable synchronous product} $\mathcal X\times\mathcal Y$
starts at the pair of initial states and acts on both coordinates by
the same letter. Its states are precisely
$(F_{\mathcal X}(w),F_{\mathcal Y}(w))$ for $w\in\Sigma^*$.
A \emph{quotient map} from $\mathcal Y$ onto $\mathcal X$ is a
surjection $\lambda:S_{\mathcal Y}\to S_{\mathcal X}$ preserving the
initial state and satisfying $\lambda(s\cdot d)=\lambda(s)\cdot d$
for every state $s$ and letter $d$. A bijective quotient map is an
\emph{isomorphism}, denoted by $\cong$ between the two machines.

In the product definition of divisibility~\cite{yao,zhaoxu},
$\mathcal X\mid\mathcal Y$ means that
$\mathcal Y\cong\mathcal X\times\mathcal Z$ for some automaton
$\mathcal Z$. Projecting this product onto $\mathcal X$ gives a
quotient map. Conversely, given a quotient map $\lambda$ from
$\mathcal Y$ onto $\mathcal X$, the reachable states of
$\mathcal X\times\mathcal Y$ are precisely $(\lambda(s),s)$.
Thus $\mathcal Y\cong\mathcal X\times\mathcal Y$.
We can therefore test divisibility directly on input words.
\begin{equation}\label{eq:divisibility}
 \mathcal X\mid\mathcal Y\quad\Longleftrightarrow\quad
 \bigl(F_{\mathcal Y}(u)=F_{\mathcal Y}(v)
        \ \Longrightarrow\ F_{\mathcal X}(u)=F_{\mathcal X}(v)
      \ \text{for all }u,v\in\Sigma^*\bigr).
\end{equation}
Indeed, an input word forces its $\mathcal Y$-state to map to its
$\mathcal X$-state. The implication is exactly what makes this a
well-defined function. It is onto by reachability and respects each
transition by appending the same letter to the two words.

\subsection{What must a filler state remember?}\label{sec:tables}
Fix $\A,\B$ as in the introduction. Write $P=\A\times\B$, and denote
its state after $w$ by $q_w=(\FA(w),\FB(w))$. When writing
$(a,b)\in P$ we mean that $(a,b)$ is a reachable state of this product.
For a candidate filler
$\C$ and one of its states $c$, consider all product states that can
occur when $\C$ is in state $c$. Their set is
\[
 T_c=\{q_w:w\in\Sigma^*,\ \FC(w)=c\}.
\]
Recovery of $\A$ means that within each $T_c$, for a given
$\B$-state $b$ there is at most one possible $\A$-state $a$.
Thus $c$ selects a table mapping each possible $b$ to the corresponding
$a$. By~\eqref{eq:divisibility}, $\A\nmid\C$ precisely when some table
contains two different $a$-values. For recovery in both directions the
table must also allow the reverse lookup, so two distinct entries must
differ in both coordinates. In that case a table with two entries witnesses both
nondivisibilities. The same product state may belong to tables for
different $c$, since different inputs can reach that product state.

To find a filler without already knowing $\C$, consider a set $T$ of
product states we would like one state to represent. For a word $z$
write $T\cdot z=\{p\cdot z:p\in T\}$, with the product transition
acting coordinatewise. If $T\subseteq T_c$, then $T\cdot z\subseteq
T_{c\cdot z}$ by determinism. In particular, any such $T$ must satisfy
\begin{equation}\label{eq:suffix}
 \begin{gathered}
 \text{For every word }z,\ \text{two members of }T\cdot z
 \text{ with the same $\B$-state}\\
 \text{have the same $\A$-state.}
 \end{gathered}
\end{equation}
For recovery in both directions one also requires this property with
$\A,\B$ interchanged. Considering continuations is essential because a letter may merge two $\B$-states while leaving
their corresponding $\A$-states distinct.

\subsection{Which two words can a filler identify?}
The condition $\A\nmid\C$ asks for just one pair of words that $\A$
distinguishes and $\C$ identifies. The extra identifications forced by
this single pair depend on whether one word is a prefix of the other.
Here $u$ is a prefix of $v$ if $v=ut$ for some word $t$.

\Needspace{11\baselineskip}
\begin{theorem}\label{thm:criterion}
A filler for $\A$ given $\B$ exists, with no size restriction,
if and only if one of the following holds.
\begin{enumerate}[label=\textup{(\roman*)}]
\item Some words $u,v$, neither a prefix of the other, satisfy
  $\FA(u)\ne\FA(v)$, and $T=\{q_u,q_v\}$ satisfies~\eqref{eq:suffix}.
\item Some word $u$ and nonempty word $t$ satisfy $\FA(u)\ne\FA(ut)$,
  and $T=\{q_{ut^k}:k\ge0\}$ satisfies~\eqref{eq:suffix}.
\end{enumerate}
Interchanging $\A,\B$ gives the criterion for the reverse direction.
A common filler exists exactly when one of
\textup{(i)} and \textup{(ii)} holds with~\eqref{eq:suffix}
required in both directions for the same $T$.
\end{theorem}

\begin{proof}
Suppose $\C$ is a filler for $\A$ given $\B$. Choose two words $u,v$ that end
in the same state $c$ of $\C$ and different states of $\A$. If neither
is a prefix of the other, $\{q_u,q_v\}\subseteq T_c$ proves (i).
Otherwise write the longer word as $ut$. Reading $t$ from $c$ returns
to $c$, so $ut^k$ ends there for every $k\ge0$. This gives (ii).

Conversely, construct $\C$ by grouping the input words into states.
The group containing $\eps$ is initial. Reading a letter appends it
to a representative word. We check that the resulting group is independent
of the representative.

In (i), group $uz$ with $vz$ for each continuation $z$ and leave
every other word in a group by itself. The sets of words beginning
with $u$ and with $v$ are disjoint, and removing the prefix from
either word recovers $z$. Thus each word belongs to just one group.
Appending a letter sends a pair to another such pair.
Condition~\eqref{eq:suffix} says precisely that the
$\B$-state resolves any ambiguity about the $\A$-state inside the pair.

In (ii), every word beginning with $u$ can be written uniquely as
$ut^kz$, where $k$ counts the full consecutive copies of $t$ immediately
after $u$, and $z$ does not start with $t$.
Group together words with the same remaining $z$. Words not beginning
with $u$ stay in singleton groups. Appending a letter $d$ to the group
for $z$ gives the group obtained by removing initial copies of $t$
from $zd$, regardless of $k$. The product states in this group before
the transition lie in $T\cdot z$ for the set in (ii), so
\eqref{eq:suffix} permits recovery here as well. For $u=\eps$ this
prefix reduction is the construction used in~\cite{zhaoxu}.

In both constructions the selected words end in one $\C$-state and
have different $\A$-states. If~\eqref{eq:suffix} holds in both
directions, the same groups also permit recovery of $\B$. The selected
words must have different $\B$-states, since $\B$ together with their
common $\C$-state recovers $\A$. Thus $\B\nmid\C$ holds as well.
\end{proof}

\section{How many states does a filler need?}\label{sec:fixed-bounds}

Throughout this section the prescribed machines \(\A,\B\) are finite.
Write \(s(\A\mid\B)\) for the minimum number of states in a finite
filler for \(\A\) given \(\B\), and \(j(\A,\B)\) for the minimum
number of states in a finite common filler. Set each minimum to
\(+\infty\) if no finite filler of the indicated kind exists.

\subsection{Lower bounds from the reachable state pairs}
A lower bound is visible in the reachable product \(P\). Fix a state
\(b\) of \(\B\), and consider the states \(a\) of \(\A\) that occur
with it. Two different such states cannot share a state of \(\C\),
since \(\B\) and \(\C\) together would then fail to determine \(a\).
Draw the pairs in \(P\) as edges of a bipartite graph on the state
sets of \(\A\) and \(\B\). Then
\[
 s(\A\mid\B)\ge\max_b\deg(b),\qquad
 j(\A,\B)\ge\max_{v}\deg(v),
\]
where the degree counts the incident edges, \(b\) ranges over the \(\B\)-states and \(v\) over both sides.
The second inequality applies the same argument in each direction.

\begin{proposition}\label{prop:fixed-lower-envelope}
Fix \(n,m\ge2\). Among incomparable pairs with \(|\A|=n\) and
\(|\B|=m\), the least possible finite values of the two minima are
\begin{align*}
 \min s(\A\mid\B)
   &=\max\left\{2,\left\lceil\frac{n+1}{m}\right\rceil\right\},\\
 \min j(\A,\B)
   &=\left\lceil\frac{\max\{n,m\}+1}{\min\{n,m\}}\right\rceil .
\end{align*}
Every integer from the first displayed value through \(n\) occurs as
\(s(\A\mid\B)\). The finite alphabet is allowed to vary with the pair.
\end{proposition}

\begin{proof}
Incomparability forces a vertex of degree at least two on each side.
For example, if every \(\A\)-state occurred with only one \(\B\)-state,
then \(\B\mid\A\) by~\eqref{eq:divisibility}. Since every state occurs in
a reachable pair, counting edges on each side gives
\(|P|\ge\max\{n,m\}+1\). The maximum degree on a side is at least
its average degree, giving the two lower bounds.

To attain the first bound, choose any integer \(k\) in the claimed
interval. We encode the \(\B\)-state as a row, the state of \(\C\)
as a column and the \(\A\)-state as the entry in that cell. Make an
\(m\)-by-\(k\) array with \(k\) distinct entries \(a_1,\ldots,a_k\)
in its first row, and put \(a_1\) also in column \(2\) of row \(2\).
Fill the remaining cells so that exactly \(n\) distinct symbols occur.
There is room because \(mk\ge n+1\). Give each cell a letter that
sends \(\A,\B,\C\) to its entry, row and column, whatever their
previous states. Choose the initial triple from one cell. All states
are accessible, and the row and column recover the entry. The first
row forces every filler to have at least \(k\) states. Column
\(2\) contains the different entries \(a_2,a_1\), proving
\(\A\nmid\C\). Thus \(\C\) is a filler of size \(k\).
The distinct entries in the first row give
\(\A\nmid\B\), and \(a_1\) in two rows gives \(\B\nmid\A\).

For common recovery both sides of the graph must satisfy the degree
bound. Assume \(n\ge m\) by symmetry. We realize the necessary \(n+1\)
edges while distributing them as evenly as possible over the
\(m\) states of \(\B\). Use one letter for each integer
\(e=0,\ldots,n\). It sends \(\B\) to the remainder of \(e\) on
division by \(m\), and \(\C\) to the integer quotient
\(\lfloor e/m\rfloor\). This gives \(\C\) exactly
\(\lceil(n+1)/m\rceil\) states. In \(\A\) give each letter its own
state except that letters \(1\) and \(m\) lead to the same state.
As in the first construction these transitions are independent of the
previous state, and we take the initial triple from letter \(0\).

The remainder and quotient recover \(e\), so \(\B,\C\) recover \(\A\).
Conversely, the only \(\A\)-state compatible with two letters is the
one for \(1,m\), and their quotients are different. Hence \(\A,\C\)
recover \(\B\). Letters \(0,1\) agree in \(\C\) but differ in both
\(\A\) and \(\B\), so \(\C\) is a common filler.
Finally, \(1,m\) agree only in \(\A\), whereas \(0,m\) agree only in
\(\B\). This proves incomparability and attains the second bound.
\end{proof}

\subsection{A finite upper bound}
The filler constructed in the proof of Theorem~\ref{thm:criterion} identifies
two words while preserving recovery. It can have infinitely many
states. For finite \(\A\) and \(\B\), the next theorem constructs a
finite filler and bounds its size.

\begin{theorem}\label{thm:finite-fixed-bound}
Let \(n=|\A|\) and let \(r=|P|\) be the number of reachable product
states. If a filler for \(\A\) given \(\B\) exists, then
\[
 s(\A\mid\B)\ \le\ r\left(2+\max\left\{r,\binom n2\right\}\right).
\]
If a common filler exists,
the same upper bound holds for \(j(\A,\B)\) with \(n\) replaced by
\(\min\{|\A|,|\B|\}\). The filler assumed to exist may be infinite.
\end{theorem}

\begin{proof}
We start with the two words identified in Theorem~\ref{thm:criterion}.
If their paths branch, it suffices to recognize two short paths and
merge their endpoints. If one word extends the other, we must build a
short loop whose successive traversals remain compatible with recovery.

Use condition~\eqref{eq:suffix} for recovery of \(\A\), and use it in
both directions for common recovery. The condition is inherited by
subsets and by images under input words. Thus if \(\C\) can store a set
of at most two possible product states satisfying the condition, it can
continue to store their set of successors after each letter. Singletons
and unordered pairs together use at most \(N=r+\binom r2\) states.

To prove \(\A\nmid\C\) we will exhibit two words that \(\C\)
identifies although \(\A\) distinguishes them. With recovery in both
directions, \(\B\) must distinguish them as well. Only accessible
states are retained.

\emph{When neither word is a prefix of the other.}
Here Theorem~\ref{thm:criterion} gives words \(u,v\) with
\(\FA(u)\ne\FA(v)\) for which \(\{q_u,q_v\}\) satisfies the recovery
condition. We recognize the two words, merge their final states
in \(\C\), and thereafter remember
both possible product states. To bound the cost of recognizing the
words, write \(u=hxu'\) and \(v=hyv'\), where the distinct letters
\(x,y\) are their first difference. Keep those letters and replace the
paths labeled \(h,u',v'\) in \(P\) by shortest paths with the same
endpoints. The resulting words reach the original endpoints, and each
of the three replacement paths has length at most \(r-1\).

Use the proper prefixes of the two shortened words as states of \(\C\).
Upon completing either word enter the state \(\{q_u,q_v\}\). Upon
reading a word \(z\) that first leaves their prefix tree, enter
\(\{q_z\}\). From either exit use the set transitions just described.
Until exit the prefix determines the product state exactly. Thus
recovery holds throughout, and the two shortened words establish
\(\A\nmid\C\). There are at most \(3r-2\) proper prefixes, counting
the shared part once. The total is at most \(N+3r-2\le r(r+2)\).

\emph{When one word must be a prefix of the other.}
Suppose no pair from the first case exists. Theorem~\ref{thm:criterion}
gives a word \(u\) reaching \(p=q_u\) and a nonempty word \(t\) such
that \(p\) and \(p\cdot t\) have different \(\A\)-coordinates and
\[
 O=\{p\cdot t^i:i\ge0\}
\]
satisfies the recovery condition. We may choose \(u\) shortest, so
\(|u|<r\). A cycle labeled \(t\) following \(u\) would identify
\(u\) and \(ut\), but \(t\) could
be long. To find a shorter cycle, consider which continuations can
still distinguish two of the \(\A\)-states in \(O\). Let \(D\) be the
set of words \(z\) for which \(O\cdot z\) contains two different
\(\A\)-coordinates.

Every word in \(D\) is a prefix of \(t^\omega=ttt\cdots\). Indeed,
if \(z\in D\), choose \(i<j\) such that \(p\cdot t^iz\) and \(p\cdot t^jz\) have
different \(\A\)-coordinates. The pair still satisfies the recovery
condition, so the words
\(ut^iz,ut^jz\) must be comparable by prefix. Cancelling their common
beginning shows that \(z\) is a prefix of \(t^{j-i}z\). Repeatedly
prepending \(t^{j-i}\) shows that \(z\) is a prefix of
\(t^{k(j-i)}z\) for every \(k\), hence of \(t^\omega\).

Suppose first that \(D\) is finite. We will find two product states
that a short word sends to the same state. Repeated application of
\(t\) from \(p\) eventually follows a cycle \(Q\). For large enough
\(a\) we have \(O\cdot t^a=Q\) and \(t^a\notin D\). Thus all points of
\(Q\) have the same \(\A\)-coordinate. Some \(p'\in O\) has a
different one, since \(p,p\cdot t\) already differ. Take \(a\) large and
divisible by the length of \(Q\). The point \(q=p'\cdot t^a\) belongs to
\(Q\), and \(q\cdot t^a=q\). Thus \(t^a\) sends \(\{p',q\}\) to \(\{q\}\).
A shortest word \(w\) doing so has \(1\le|w|\le N-1\), by taking a
shortest path among the \(N\) singletons and pairs.

Let \(v\) be a shortest word reaching \(p'\). Give \(\C\) a path
labeled \(v\) followed by a cycle labeled \(w\). On arrival at the
start of the cycle the actual product state is \(p'\), and after each
full turn it is \(q\). We can therefore assign
\(\{p',q\}\), a subset of \(O\), to the cycle start and \(\{p',q\}\cdot z\) to the position
after each proper prefix \(z\) of \(w\). If a letter leaves the
initial path, enter the singleton containing the actual product state
after that letter. If a letter \(d\) leaves the cycle at position
\(z\), enter \(\{p',q\}\cdot zd\). From either exit apply the set transitions.
This defines \(\C\) on every input and ensures recovery. The words
\(v,vw\) reach the same cycle state and have different
\(\A\)-coordinates. The path, cycle and sets together use at most
\((r-1)+(N-1)+N\le r(r+2)\) states.

Now suppose \(D\) is infinite. Here we shorten the word labeling the
cycle by bounding the period of \(t^\omega\). Once two \(\A\)-states coincide, every
continuation keeps them equal. Thus \(D\) is prefix-closed, and it
consists of all prefixes of \(t^\omega\). Some pair of
\(\A\)-coordinates in \(O\) must stay distinct along the whole word.
Otherwise each pair would coincide after a finite prefix, and the
longest of those prefixes would leave just one \(\A\)-coordinate.
Follow a pair that stays distinct. There are only \(L=\binom n2\)
unordered pairs of distinct \(\A\)-states, so a pair repeats within
\(L\) steps. From its first occurrence, repeat the word between the
two occurrences forever. Each traversal returns to the same two-element
set, even if it exchanges the two states. Thus every prefix of this
infinite word still separates the original pair and belongs to \(D\). The
infinite word is therefore \(t^\omega\) itself.

This gives \(t^\omega\) an eventual period of length at most \(L\).
It is already a period from the start, since two early positions can
be compared after shifting both forward by a large multiple of
\(|t|\). To see that the least period length divides \(|t|\), write
\(|t|\) as a multiple of the least period plus a remainder. Shifting
the infinite word by \(|t|\) fixes it, and so does shifting by that
multiple. Thus a positive remainder would be a smaller period.
Hence \(t=x^h\) for a word
\(x\) of length at most \(L\). On the orbit of \(p\) under \(x\),
some power \(x^{h'}\), with \(1\le h'\le r\), acts exactly as \(x^h\).
To see this, follow the sequence \(p,p\cdot x,p\cdot x^2,\ldots\).
Its first \(r\) positive steps contain every state that occurs at a
positive step, since the sequence has entered a cycle by step \(r\).
Choose \(h'\) in that range giving the same state as step \(h\).
Applying any further power of \(x\) preserves this equality, so the two
powers agree on the entire sequence. With \(w=x^{h'}\)
we now have \(|w|\le rL\), \(w^\omega=t^\omega\), and
\(p\cdot w^i=p\cdot t^i\) for every \(i\ge0\).

Use a path labeled \(u\) followed by a cycle labeled \(w\). Assign
\(O\) to the cycle start and its image \(O\cdot z\) to the position
after each proper prefix \(z\) of \(w\). Since \(O\cdot w\subseteq O\),
these assignments remain valid after every full turn. A deviation from the
initial path enters a copy of \(P\) at the actual product state.
For a deviation \(d\) from the cycle at position \(z\), the word
\(zd\) is not a prefix of \(t^\omega\). All points of \(O\cdot zd\) thus have
the same \(\A\)-coordinate. Enter the same copy of \(P\) at any point
of \(O\cdot zd\) and follow its transitions thereafter. Its
\(\A\)-coordinate stays correct on every subsequent input. In the
common case the reverse condition also forces all points of \(O\cdot zd\) to have the same
\(\B\)-coordinate, so the stored point is the actual product state.
The words \(u,uw\) are identified at the cycle start although \(\A\)
distinguishes them. We used at most \((r-1)+rL+r\le r(L+2)\) states.
Taking the larger of \(r(r+2)\) and \(r(L+2)\) gives the stated bound.
For recovery in both directions we may
interchange the two coordinates and take the smaller bound.
\end{proof}

For a finite alphabet these bounds also give a procedure to find the
minimum or decide that no filler exists. For each size from one to the
applicable bound, enumerate the transition tables on that many labeled
states, with state one initial. Traverse the reachable triples of
\(\A\times\B\times\C\) for each table. The triples give exactly the
sets \(T_c\) of Section~\ref{sec:tables}, so they test both the required
recoveries and the failures of divisibility. The first successful size
is the minimum. Once the bound has been exhausted, Theorem~\ref{thm:finite-fixed-bound}
excludes even an infinite filler.

\section{Exact minima and extremal sizes}\label{sec:families}

We now keep track of the transitions as well as the reachable pairs.
With one input letter, both machines count steps along a single run.
With two independently driven counters, the input can advance either
coordinate while leaving the other fixed. This difference changes
which filler automata exist and how many states they need.

\subsection{Automata with one input letter}\label{sec:unary}

A finite accessible automaton with one input letter has a single run.
Write \(L(u,p)\) when this run visits \(u\) states before entering a
cycle of \(p\) states, where \(u\geq 0\) and \(p\geq 1\).
Two input lengths \(i<j\) reach the same state exactly when
\(i\geq u\) and \(p\) divides \(j-i\).
Thus \(L(u,p)\mid L(v,q)\) exactly when \(u\leq v\) and \(p\mid q\).
Indeed, \(v\) and \(v+q\) give the necessary conditions, and those
conditions ensure that every equality of states in \(L(v,q)\) also
holds in \(L(u,p)\). Here and below $\lcmop$ and $\gcd$ denote the least common multiple
and greatest common divisor of integers, respectively. In the reachable
product a pair of states repeats
when both coordinates repeat. Hence
\[
 L(u,p)\times L(v,q)\cong L\bigl(\max\{u,v\},\lcmop(p,q)\bigr).
\]

\begin{theorem}\label{thm:unary}
Let \(\A=L(u,p)\) and \(\B=L(v,q)\). Put \(h_A=u\) if \(u>v\) and
\(h_A=0\) otherwise. Write \(p\) as the product of one prime power
for each prime dividing \(p\). Let \(d_A\) be the product of those
prime powers that do not divide \(q\), with empty product \(1\).
Define \(h_B,d_B\) by interchanging \(\A\) and \(\B\).

A filler for \(\A\) given \(\B\) exists if and only if
\[
                      h_A<u\quad\text{or}\quad d_A<p.
\]
In this case \(s(\A\mid\B)=h_A+d_A\), attained by
\(L(h_A,d_A)\). Interchanging the two automata gives \(s(\B\mid\A)\)
and its existence condition.

Put \(H=\max\{h_A,h_B\}\) and \(D=\lcmop(d_A,d_B)\).
A common filler exists if and only if
\[
                         H<u\quad\text{or}\quad p\nmid D .
\]
In this case \(j(\A,\B)=H+D\), attained by \(L(H,D)\).
Each stated minimizer is unique up to isomorphism and divides every
filler for the corresponding problem.
\end{theorem}

\begin{proof}
We first find the least tail length and period that permit recovery
from the product. It then suffices to test whether that second factor
can already determine the target by itself.

Let \(\C=L(t,k)\). By the product formula, \(\A\mid\B\times\C\)
requires \(\max\{v,t\}\geq u\) and \(p\mid\lcmop(q,k)\), and these
two conditions suffice. The first says \(t\geq h_A\). For the second,
consider a prime occurring in \(p\) with exponent \(e\). Its exponent
in \(\lcmop(q,k)\) is the larger of its exponents in \(q\) and \(k\).
If \(q\) supplies fewer than \(e\) copies, \(k\) must supply all \(e\).
Thus the period condition is \(d_A\mid k\). We have proved that the
factors satisfying recovery are exactly those divisible by
\(L(h_A,d_A)\). Since \(h_A\leq u\) and \(d_A\mid p\), this least
factor determines \(\A\) exactly when \(h_A=u\) and \(d_A=p\).
In that event every factor satisfying recovery also determines \(\A\).
Otherwise \(L(h_A,d_A)\) is itself a filler for \(\A\) given \(\B\).

Imposing recovery in both directions gives \(t\geq H\) and \(D\mid k\),
so we now test \(L(H,D)\). Whenever both recovery conditions hold,
if \(\C\) alone determines \(\A\), one can compute \(\A\) from \(\C\) and then \(\B\) from \(\A\) and \(\C\). The converse follows by symmetry. It therefore
suffices to test \(\A\nmid L(H,D)\), which gives the second
disjunction. Finally, divisibility of unary automata can only increase
the tail length and the cycle length. To attain the sum of the two
least lengths, both must be attained separately. If infinite second
factors are allowed, the only infinite accessible unary run visits a
new state at every step. Its state specifies the entire input length
and so determines both original automata.
\end{proof}

For the cycles of lengths \(12=4\cdot 3\) and \(18=2\cdot 9\), the
missing prime powers are \(4\) and \(9\), respectively. These are the
two directional minima. A period sufficient for both directions must
be divisible by \(36\), so a factor with that period determines both
original counters on its own. Thus no common filler exists.

\subsection{Counters driven by separate letters}

Over \(\{x,y\}\), let \(\A\) count occurrences of \(x\) modulo \(n\)
and let \(\B\) count occurrences of \(y\) modulo \(m\), with
\(n,m\geq 2\). Each counter starts at zero and ignores the letter
counted by the other. Writing \(\mathbb Z_k\) for the residues modulo
\(k\) under addition, the reachable product has state set
\(G=\mathbb Z_n\times\mathbb Z_m\), since the word \(x^a y^b\) reaches
\((a,b)\) for \(0\leq a<n,\ 0\leq b<m\).
Write \(p(k)\) for the least prime divisor of \(k\geq 2\).

\begin{theorem}\label{thm:counters}
For the independent counters, with \(g=\gcd(n,m)\),
\[
\begin{array}{c@{\qquad}ccc}
\toprule
 &s(\A\mid\B)&s(\B\mid\A)&j(\A,\B)\\ \midrule
 g>1 & n&m&\lcmop(n,m)\\
 g=1 & n\,p(m)+1 & m\,p(n)+1 & nm+1 \\ \bottomrule
\end{array}
\]
\end{theorem}

\begin{proof}
When \(g>1\) we store a sum of the two counts, chosen so that the
known counter lets us subtract its contribution. When \(g=1\) we
instead discard the first letter and use the known counter to recover
it. To prove optimality even for fillers that retain other information
about the input history, we count which changes in the two counters
can occur around a loop of an arbitrary filler.

\smallskip\noindent
\emph{Constructions for \(g>1\).}
Let \(X,Y\) be the numbers of \(x\)'s and \(y\)'s read. Following
the modular-sum construction used for counters in \cite{fusion},
maintain \(X+(n/g)Y\bmod n\). Reading \(x\) adds \(1\), and reading
\(y\) adds \(n/g\). Knowing \(Y\bmod m\) determines the second
summand modulo \(n\) because \((n/g)m\) is a multiple of \(n\).
Subtracting it gives \(X\bmod n\). The words \(y\) and \(x^{n/g}\)
give the same sum and different \(\A\)-states. Thus the sum defines
a filler for \(\A\) given \(\B\). Conversely, the words
\(\eps,x,\ldots,x^{n-1}\) all leave \(\B\) at zero. Their \(n\)
different \(\A\)-states must be distinguished by any factor satisfying recovery,
so \(s(\A\mid\B)=n\). The reverse minimum is \(m\) by symmetry.

For a common filler, put \(l=\lcmop(n,m)\)
and store
\[
                         (l/n)X+(l/m)Y\pmod l .
\]
If \(Y\bmod m\) is known, subtract its contribution. The remaining
residue identifies \(X\bmod n\), since \((l/n)i\equiv(l/n)j\pmod l\)
holds exactly when \(i\equiv j\pmod n\). The same argument recovers
\(Y\bmod m\) when \(X\bmod n\) is known. The two words \(x^{n/g}\)
and \(y^{m/g}\) both give the sum \(l/g\) and differ in both original
coordinates. This common filler uses at most \(l=nm/g\) states.

\smallskip\noindent
\emph{Constructions for \(g=1\).}
Use a separate state for the empty word. Either first letter takes
\(\C\) from that state to \((0,0)\). From then on it counts \(x\)
modulo \(n\) and \(y\) modulo \(p(m)\) in the remaining suffix.
For a nonempty word the full \(y\)-count modulo \(p(m)\) is known
from \(\B\), since \(p(m)\mid m\). Subtract the stored suffix
\(y\)-count modulo \(p(m)\). The difference is \(0\) if the omitted
letter was \(x\) and \(1\) if it was \(y\). We can therefore restore
the omitted contribution to the \(x\)-count. The separate initial
state decodes to zero. The words \(x,y\) reach the same state of
\(\C\) and different states of \(\A\). This construction uses
\(n\,p(m)+1\) states, and exchanging the counters gives
\(m\,p(n)+1\) in the reverse direction.

For a common filler, store the two suffix counts
modulo \(n,m\) themselves. Comparing either known full count with
its stored suffix count identifies the first letter and hence the
other full count. Again \(x,y\) reach the same filler state and
differ in both counters. There are \(nm+1\) states.

\smallskip\noindent
\emph{Lower bounds from loops.}
Fix a finite filler \(\C\) for \(\A\) given \(\B\). Two
words reach the same state of \(\C\) with different \(x\)-counts
modulo \(n\). Appending a common word preserves the difference, since
both counts increase by the same amount. Starting at that state, we
can reach a set \(Q\) of states in which every state can reach every
other and from which neither letter can lead out. Such a set exists
in every finite transition graph. Group mutually reachable states
into components and follow edges between components until there is
no outgoing edge. Every state of \(Q\) is still reached with at least
two different \(x\)-counts.

Fix \(d\in Q\). Each word adds a pair of residues to the counters,
regardless of their initial values. Let \(K\) consist of the pairs
added by words that take \(d\) back to \(d\). This is a subgroup of
\(G\). The empty word adds zero, and concatenating two loops adds
their pairs. If a loop adds \(k\), finiteness of \(G\) gives
\(rk=0\) for some \(r\geq 1\). Reading the loop \(r-1\) times
therefore adds \(-k\).

For any \(e\in Q\), the pairs added along paths from \(d\) to \(e\)
differ by elements of \(K\). Indeed, appending the same return path
from \(e\) to \(d\) to any two such paths gives two loops, and the
added return pair cancels upon subtraction. Thus \(e\) specifies
one translate \(z+K=\{z+k:k\in K\}\), also called a coset, containing
all the pairs added along these paths. Every pair in \(G\) can be
added by a word, and every word read from \(d\) ends in \(Q\).
Consequently every coset occurs. Since the cosets partition \(G\)
into sets of size \(|K|\),
\[
                             |Q|\geq nm/|K|.
\]

Choose a counter pair \(z\) reached by a word ending at \(d\).
Appending loops shows that every pair in \(z+K\) also occurs at
\(d\). No two such pairs can agree in the second coordinate and
differ in the first, since \(\B\) and \(\C\) together determine
\(\A\). Thus projection onto \(\mathbb Z_m\) maps \(K\) bijectively to
a subgroup. Its translates partition the \(m\) residues into sets of
size \(|K|\), so \(|K|\) divides \(m\). If \(\C\) is a common filler,
projection onto \(\mathbb Z_n\) is injective as well.
Then \(|K|\) divides \(g\), giving at least \(nm/g\) states and
proving optimality of the two-direction construction for \(g>1\).

\smallskip\noindent
\emph{The extra state for coprime moduli.}
Suppose \(g=1\). The first coordinates of elements of \(K\) form a
subgroup of \(\mathbb Z_n\), so their number divides \(n\). It also
divides \(|K|\), since the elements with any given first coordinate
are a translate of those with first coordinate zero. Since \(|K|\mid m\)
and \(\gcd(n,m)=1\), zero is the only possible first coordinate in \(K\).
The second coordinates in \(K\) cannot cover all of \(\mathbb Z_m\).
Otherwise, starting with either of the two different first
coordinates possible at \(d\), we could append a loop to make the
second coordinate zero. Both resulting words would then have the
same \(\B\)- and \(\C\)-states but different \(\A\)-states.
Thus \(|K|\) is a proper divisor of \(m\), so
\(m/|K|\geq p(m)\) and \(|Q|\geq n\,p(m)\). For a common filler,
\(|K|\mid g=1\) gives \(|Q|\geq nm\).

In either case the initial state of \(\C\) lies outside \(Q\).
Suppose it belonged to \(Q\), and fix a path from \(d\) to that
initial state. For any two words reaching the same state of \(\C\),
prepend this path to both. We obtain two paths from \(d\) to the
same state in \(Q\), so their added pairs differ by an element of
\(K\). Removing the shared prefix leaves this difference unchanged.
Its first coordinate is zero, so the original words have the same
\(\A\)-state. This would give \(\A\mid\C\), contradicting the
choice of \(\C\). Counting the initial state in addition to \(Q\)
gives the two lower bounds \(n\,p(m)+1\) and \(nm+1\). Symmetry
gives the remaining directional bound.
\end{proof}

For distinct primes \(n,m\), all three minima are \(nm+1\).
In particular, a two-state target can require a filler with
\(2m+1\) states as \(m\) ranges over the odd primes.

\subsection{How large can a filler be?}\label{sec:extremal}

There are two different size questions even when $|\A|=n$ and $|\B|=m$
are fixed. One concerns the largest \emph{minimum} over all feasible
pairs of these sizes. The counter examples in Theorem~\ref{thm:counters}
give lower bounds on these worst cases, and
Theorem~\ref{thm:finite-fixed-bound} gives upper bounds since the
reachable product has at most $nm$ states. The exact largest minimum
for general $n,m$ is not determined here, even if one restricts to
two input letters.

The other question concerns the size of a filler for one fixed pair
once minimality is dropped. Here there is no finite maximum. The
construction below also tells us how to enlarge a filler in two
different ways, which we will use when comparing the two directions.

\begin{proposition}\label{prop:large-fillers}
Let $\A,\B$ be finite, and let $E$ be a finite filler for $\A$ given
$\B$. For every positive integer $M$ there are two incomparable finite
fillers for $\A$ given $\B$, each with more than $M$ states and with
$E$ as a quotient. If $E$ is a common filler, the two larger automata
can be chosen to be common fillers as well.
\end{proposition}

\begin{proof}
Suppose first that the alphabet contains two distinct letters $x,y$.
Choose words $u,v$ that reach the same state of $E$ and different
states of $\A$. We will add a counter to $E$ whose readings agree on
$u,v$. The product will retain everything that $E$ can recover while
leaving these two inputs indistinguishable.

Write $\#_x(w)$ for the number of occurrences of $x$ in $w$. Let
$\Delta_x=\#_x(u)-\#_x(v)$, and define $\Delta_y$ in the same way.
Choose integer weights $\alpha,\beta$, at least one nonzero, such
that $\alpha\Delta_x+\beta\Delta_y=0$. One may take
$(\Delta_y,-\Delta_x)$ if either difference is nonzero and $(1,0)$
otherwise. Then the count
$f(w)=\alpha\#_x(w)+\beta\#_y(w)$ agrees on $u,v$.
Choose a letter of nonzero weight $c$ and distinct primes $p,q$ larger
than $M$, $|E|$ and $|c|$. For $t=p,q$ let $E_t$ record the state of
$E$ and $f(w)\bmod t$. The new readings on $u,v$ still coincide.
If $E$ is a common filler, $\B$ also distinguishes $u,v$,
since $\B$ and $E$ together determine $\A$. Thus the same pair
witnesses both required failures of divisibility for $E_t$.

To compare $E_p$ and $E_q$, repeatedly read the letter of weight $c$.
Once the run of $E$ enters a cycle, let its length be $\ell\le |E|$.
The added counter returns after exactly $t$ steps, so the eventual
cycle in $E_t$ has length $\ell t$, the least common multiple of the coprime
integers $\ell$ and $t$. A quotient sends a cycle
to a cycle whose length divides the original length. Neither $\ell p$
nor $\ell q$ divides the other, so these fillers are incomparable, and
both have more than $M$ states.

For a one-letter alphabet, keep the tail length of $E$ and multiply
its period by either of two distinct primes $p,q$ larger than
$M,|E|,|\A|,|\B|$. Each new automaton maps onto $E$ by reducing its cycle
position modulo the old period. By the unary divisibility test in
Section~\ref{sec:unary}, a target divides the new automaton exactly when
its tail fits and its period divides the enlarged period. The new
prime exceeds the target's period and hence does not change this
test. Each target that fails to divide $E$ therefore also fails to divide
the enlarged automaton. Both automata are therefore fillers of the
required kind. Their enlarged periods do not divide each other, giving
the asserted incomparability.
\end{proof}

\section{How the two filler automata are related}
\label{sec:relations}

For the unary cycles of lengths \(12\) and \(18\),
Theorem~\ref{thm:unary} gives a filler in each direction, although
there is no common filler. Could one choice of \(\C_2\) still
determine the state of a suitable \(\C_1\)? More generally, which
relations are possible, and which survive when both fillers must be
as small as possible?

\subsection{When can one filler divide the other?}

Choose a filler \(\C_1\) for \(\A\) given \(\B\) and a filler
\(\C_2\) for \(\B\) given \(\A\), as in~\eqref{eq:two-directions}.
Write \(D=\C_1\times\C_2\) for their reachable product.
We say that \(U\) \emph{properly divides} \(V\) if
\(U\mid V\) and \(V\nmid U\). When two accessible automata
divide each other, they distinguish exactly the same pairs of input
words. Matching the states reached by each word then gives an isomorphism.

\begin{proposition}\label{prop:joint-product}
For arbitrary state sets,
\[
                D\times\A\ \cong\ D\times P\ \cong\ D\times\B .
\]
Exactly one of the following holds. Either \(D\) is a common filler
or \(P\mid D\). The first case holds precisely when some
words \(u,v\) reach different \(\A\)-states and reach the same state
in each of \(\C_1,\C_2\). In particular, if one filler divides the
other, the one that maps onto the other is a common filler.
\end{proposition}

\begin{proof}
From a state of \(D\times\A\) we can read \(\C_2\) and \(\A\), which
together determine \(\B\). Thus we can fill in the missing coordinate
of \(D\times P\), and projection gives the inverse map. The same
argument uses \(\C_1\) to fill in \(\A\) from \(D\times\B\).
Consequently, if \(D\) alone determines either original state, it
determines both. Otherwise there are words with the same \(D\)-state
and different \(\A\)-states. Their \(\B\)-states must also differ,
since \(\B\) together with \(D\) determines \(\A\). These words
witness both failures of divisibility required of a common filler.
Finally, if \(\C_1\mid\C_2\), then \(D\cong\C_2\).
As \(\B\nmid\C_2\), the first case applies. Interchanging the two automata
proves the other implication.
\end{proof}

\begin{theorem}\label{thm:orders}
Fix finite \(\A,\B\). If either direction is impossible, no pair
\((\C_1,\C_2)\) exists. If both directions are possible but no common
filler exists, every pair is incomparable and its product
determines \(P\). If a common filler exists, one
can realize isomorphism, proper divisibility in either direction,
and incomparability. The list is the same whether the fillers must
be finite or may have arbitrary state sets.
\end{theorem}

\begin{proof}
Proposition~\ref{prop:joint-product} excludes any comparable pair
in the absence of a common filler, and shows that every available pair
then determines \(P\). Conversely, once a common filler exists,
Theorem~\ref{thm:finite-fixed-bound} supplies a finite one, \(E\).
By Proposition~\ref{prop:large-fillers}, there are two incomparable
finite common fillers \(E_p,E_q\), with
\(E\) a proper quotient of each. Now choose
\((E,E),(E,E_p),(E_p,E),(E_p,E_q)\), respectively.
The finite bound applies in the individual directions as well. Thus
every case that can occur with arbitrary state sets also occurs with
finite ones.
\end{proof}

For the cycles of lengths \(12\) and \(18\), every choice therefore
gives incomparable fillers. With the optimal periods \(4\) and \(9\),
their joint reading is the input length modulo \(36\). This recovers
both original residues, although neither reading determines the other.

\subsection{What do two smallest fillers determine?}

Here a filler is optimal if its number of states is the minimum for
its own direction. The two optima can be isomorphic exactly when
\[
   s(\A\mid\B)=s(\B\mid\A)=j(\A,\B)<\infty .
\]
Indeed, a common filler attaining this value can be chosen twice.
Conversely, either member of an isomorphic optimal pair is a common
filler and attains both minima. If the two optima are merely
comparable, the larger one is still a common filler by
Proposition~\ref{prop:joint-product}. Its size is the larger of the
two directional minima. Thus \(j(\A,\B)\) must equal this larger
minimum, since every common filler meets both
directional lower bounds.

For a particular pair of fillers, we can ask which state information
each reading supplies on its own. Their \emph{greatest common quotient}
is an automaton \(F\) such that \(F\mid\C_1\), \(F\mid\C_2\), and every
other quotient of both divides \(F\). It is unique up to isomorphism. To see that it exists, make a bipartite graph with the
states of \(\C_1\) on the left and those of \(\C_2\) on the right. A
word gives an edge between the two states it reaches. Any state that
can be read from either automaton must have the same value at both ends
of each edge, hence throughout each connected component. Conversely,
each endpoint determines its component. Each letter sends edges to
edges, so it sends an entire component into one component. The
component containing the two initial states serves as the initial state.
The resulting automaton has the required quotient property, since the
map to any other common quotient is forced on each connected component.

This shared information tests the order of a given optimal pair.
We have \(\C_1\mid\C_2\) exactly when \(\A\mid\B\times F\).
In the forward implication \(F\cong\C_1\), by the defining property
of \(F\). For the converse, \(F\mid\C_1\) implies \(\A\nmid F\).
Hence \(F\) is a filler for \(\A\) given \(\B\). Optimality of \(\C_1\)
forces its quotient \(F\) to have the same number of states, so their
quotient map is an isomorphism. Since \(F\mid\C_2\), this gives
\(\C_1\mid\C_2\).

For the independent counters of Theorem~\ref{thm:counters}, we can
calculate both the joint reading \(D\) and the shared reading \(F\).
Let \(a=\#_x(w)\bmod n\) and \(b=\#_y(w)\bmod m\) be the original
states after input \(w\), with \(n,m\ge2\).

\Needspace{12\baselineskip}
\begin{proposition}\label{prop:shared-counter-states}
Suppose \(\gcd(n,m)>1\). Up to isomorphism the individually
optimal fillers have readings
\[
 r_1=a+hb\pmod n,\qquad r_2=ka+b\pmod m,
\]
where \(0<h<n,\ 0<k<m,\ n\mid mh,\ m\mid nk\). Every such choice
occurs. For these readings let \(t=\gcd(n,1-hk)\). Then
\[
 t=\gcd(m,1-hk),\qquad |D|=nm/t,\qquad |F|=t .
\]
Each joint reading is compatible with exactly \(t\) original pairs
\((a,b)\). In particular, \(|D|\,|F|=nm\).
The state of the greatest common quotient \(F\) can be
read as \(r_1\bmod t\) from the first filler or \(h r_2\bmod t\)
from the second.
\end{proposition}

\begin{proof}
Theorem~\ref{thm:counters} gives \(|\C_1|=n\). Fix \(b\).
All \(n\) values of \(a\) occur, and two different values must use
disjoint sets of \(\C_1\)-states if \(a\) is to be recovered.
There are just \(n\) available states, so each pair \((a,b)\)
determines a unique \(\C_1\)-state. Thus \(\C_1\) is a quotient of
the counter product. In that product the two letters commute, so they
also commute in \(\C_1\). At \(b=0\), successive inputs of \(x\) run
through all \(n\) states. Number them modulo \(n\) around this cycle,
starting at the initial state. If \(y\) takes \(0\) to \(h\), then
commutation makes it take \(i\) to \(i+h\) for every \(i\). Since
\(y^m\) fixes every original state, \(n\mid mh\). If \(h=0\),
the reading would give \(a\) outright. For every admissible nonzero
\(h\), knowing \(b\) lets us recover \(a\) by subtracting \(hb\).
The words \(x^h,y\) have the same reading and different \(a\)-values.
Interchanging the counters gives the formula and conditions for \(k\).

To count the possible joint readings, first find all pairs \((a,b)\)
giving \((r_1,r_2)=(0,0)\). The second reading forces
\(b=-ka\bmod m\). Substitution into the first is well defined because
\(n\mid mh\), and gives \((1-hk)a=0\bmod n\). Dividing the coefficient
and modulus by their greatest common divisor \(t\) shows that \(a\)
must be a multiple of \(n/t\). There are exactly \(t\) such residues.
Eliminating
\(a\) first gives \(\gcd(m,1-hk)\) choices of \(b\), so the two
counts agree. The readings add coordinatewise. Subtracting any
fixed original pair with a given joint reading therefore matches all
pairs giving that reading bijectively with the pairs giving zero.
All \(nm\) original pairs occur, so there are \(nm/t\) joint readings.

To find the greatest common quotient, consider any quotient of
\(\C_1\). The letter \(x\) runs around a single cycle in \(\C_1\),
so it also runs around a single cycle in the quotient. If
this cycle has length \(d\), then \(d\mid n\). Numbering its states
from the initial one makes \(x\) add \(1\) and \(y\) add \(h\) modulo \(d\).
If this is a quotient of \(\C_2\) as well, one \(x\) must
act like \(k\) copies of \(y\), since those inputs have the same
action in \(\C_2\). Thus \(hk=1\bmod d\), so \(d\mid t\).
We can realize the full \(t\)-state cycle. Indeed, \(t\) divides both
moduli and \(hk=1\bmod t\), giving
\[
          h r_2=h(ka+b)=a+hb=r_1\pmod t .
\]
All \(t\) residues occur, already on powers of \(x\). Reduction
modulo \(d\) maps this shared reading to every common quotient just
described. This proves the required universal property.
\end{proof}

\begin{corollary}\label{cor:counter-order}
For the independent counters, write \(g=\gcd(n,m)\).
Individually optimal fillers can satisfy \(\C_1\mid\C_2\) exactly when
\[
 \begin{cases}
 n\mid m\ \text{and}\ \gcd(n,m/n)=1, &g>1,\\
 n\ \text{is prime}, &g=1 .
 \end{cases}
\]
Interchanging \(n,m\) gives the reverse criterion. An isomorphic pair
of optima exists exactly when \(n=m\) or \(n,m\) are distinct primes.
\end{corollary}

\begin{proof}
For \(g>1\), \(\C_1\mid\C_2\) holds exactly when their greatest common
quotient has all \(n\) states of \(\C_1\). By
Proposition~\ref{prop:shared-counter-states}, this means
\(hk=1\bmod n\). Then \(h\) is invertible modulo \(n\), so \(n\mid mh\)
forces \(n\mid m\). In turn, \(m\mid nk\) makes \(k\) a multiple of
\(m/n\). Its invertibility modulo \(n\) therefore requires
\(\gcd(n,m/n)=1\). Conversely, under these two conditions take \(k=m/n\)
and choose \(h\) as its inverse modulo \(n\).

For \(g=1\), if \(\C_1\mid\C_2\) then \(\C_2\) is a common filler,
so \(j(\A,\B)=s(\B\mid\A)\). Theorem~\ref{thm:counters} gives \(nm+1=m p(n)+1\),
where \(p(n)\) is the least prime divisor of \(n\). Thus \(n\) is prime.
Conversely, when \(n\) is prime the \((nm+1)\)-state common filler
is already optimal for \(\B\) given \(\A\).
After a separate initial state,
it counts both residues of the suffix following the first letter.
Reducing the second residue modulo \(p(m)\) and retaining the separate
initial state gives the optimal filler for \(\A\) given \(\B\)
constructed in the same theorem. This projection proves divisibility. The isomorphism
criterion follows by checking when the three minima in
Theorem~\ref{thm:counters} coincide.
\end{proof}

\begin{example}\label{ex:shared-counter-states}
For \(n=2,m=4\), the only optimal readings are \(a+b\bmod2\) and
\(2a+b\bmod4\). The four-state automaton is a common filler.
Subtracting \(b\) recovers \(2a\bmod4\), which determines \(a\), and
subtracting \(2a\) recovers \(b\). The words \(x\) and \(y^2\) give
the same four-state reading and differ in both original states.
The common minimum thus equals the larger directional
minimum, four. Yet \(h=1,k=2\) give \(t=1\).
The two optimal fillers have a one-state greatest common quotient and
are necessarily incomparable. Their joint reading determines all
eight original states.

For \(n=m=6\), choosing \(h=k=1\) makes the two optimal readings
identical. Choosing \(h=k=2\) instead gives incomparable six-state
fillers with \(t=3\). From either reading one can recover \(a+2b\bmod3\),
using \(r_1\bmod3\) or \(2r_2\bmod3\). Together the readings distinguish
\(12\) cases among the \(36\) original pairs. For instance, the pairs
\((0,0),(2,2),(4,4)\) all give \((r_1,r_2)=(0,0)\).
Thus even for the same prescribed automata and the same optimal sizes,
the choice of fillers can change both what one reading reveals about
the other and what their joint reading reveals about the original states.
\end{example}

\section*{Declaration of generative AI and AI-assisted technologies}
OpenAI's ChatGPT was used to develop and check mathematical arguments
and to prepare the English text of this draft.

\begingroup
\small
\setlength{\bibsep}{2pt plus 1pt}

\endgroup
\end{document}